\documentclass[doublecol]{epl2}
\makeatletter
\let\epl@pacsset\@empty
\makeatother
\usepackage{ulem}
\usepackage{graphicx}
\usepackage{amsmath,amssymb,amsfonts,amsthm}
\usepackage{tabularx,array}
\usepackage{longtable,booktabs}
\usepackage{dsfont,bbm}
\usepackage{dcolumn}
\usepackage{bm}
\usepackage{multirow}
\usepackage{mathrsfs}
\usepackage{url}
\usepackage[colorlinks=true,citecolor=blue]{hyperref}

\hypersetup{
    colorlinks=true,
    linkcolor=black,
    filecolor=black,
    urlcolor=black,
}

\usepackage{mathrsfs}
\usepackage{amsfonts}
\usepackage{amsbsy}
\usepackage{dcolumn}
\usepackage{multirow}
\usepackage{color}

\newcommand{\bs}{\boldsymbol}

\newcommand{\ACA}{$A_2$Cr$_3$As$_3$}
\newcommand{\KCA}{K$_2$Cr$_3$As$_3$}
\newcommand{\CCA}{Cs$_2$Cr$_3$As$_3$}
\newcommand{\bk}{\boldsymbol k}

\makeatletter

\newcommand{\lyxmathsym}[1]{\ifmmode\begingroup\def\b@ld{bold}
  \text{\ifx\math@version\b@ld\bfseries\fi#1}\endgroup\else#1\fi}

\@ifundefined{textcolor}{}
{%
 \definecolor{BLACK}{gray}{0}
 \definecolor{WHITE}{gray}{1}
 \definecolor{RED}{rgb}{1,0,0}
 \definecolor{GREEN}{rgb}{0,1,0}
 \definecolor{BLUE}{rgb}{0,0,1}
 \definecolor{CYAN}{cmyk}{1,0,0,0}
 \definecolor{MAGENTA}{cmyk}{0,1,0,0}
 \definecolor{YELLOW}{cmyk}{0,0,1,0}
 }

\makeatother

\title{Nodeless spin-triplet pairing in K$_{2}$Cr$_{3}$As$_{3}$ evidenced by $\mu$SR}
\shorttitle{Nodeless spin-triplet pairing in K$_2$Cr$_3$As$_3$}
\author{
Hao-Yuan Tang\inst{1}\thanks{Hao-Yuan Tang, Ke-Liang Chen
and Sheng-Li Guo contributed equally to this work.},
Ke-Liang Chen\inst{2,3,4}\textsuperscript{\ensuremath{\mathrm{(a)}}},
Sheng-Li Guo\inst{1}\textsuperscript{\ensuremath{\mathrm{(a)}}},
Zhi-Cheng Xu\inst{1},
Yi-Jian Hu\inst{2,3,4},
J. K. Bao\inst{6},
Z. T. Tang\inst{1},
Ling-Feng Xie\inst{1},
Xun Pan\inst{1},
B. A. Frandsen\inst{7,8},
L. Liu\inst{7},
S. C. Cheung\inst{7},
T. J. Munsie\inst{9},
M. N. Wilson\inst{9},
Y. P. Cai\inst{9},
G. M. Luke\inst{9},
Y. J. Uemura\inst{7},
Guang-Han Cao\inst{1,10},
Wen Huang\inst{3,4}\thanks{Corresponding authors:
huangwen@gbu.edu.cn; ningfl@zju.edu.cn.},
Fan-Long Ning\inst{1,10,12,13}\textsuperscript{\ensuremath{\mathrm{(b)}}}
}

\shortauthor{H.-Y. Tang et al.}
\shortauthor{H.-Y. Tang \etal}
\institute{
\inst{1} School of Physics, Zhejiang University, Hangzhou 310027, China\\
\inst{2} Department of Physics, Southern University of Science and Technology, Shenzhen, China\\
\inst{3} School of Physical Sciences, Great Bay University, Dongguan 523000, China\\
\inst{4} International Quantum Academy, Shenzhen 518048, China\\
\inst{5} Southern University of Science and Technology, Shenzhen, China\\
\inst{6} Department of Physics, Columbia University, New York, New York 10027, USA\\
\inst{7} Department of Physics and Astronomy, Brigham Young University, Provo, Utah 84602, USA\\
\inst{8} Department of Physics and Astronomy, McMaster University, Hamilton, Ontario, Canada L8S 4M1\\
\inst{9} Collaborative Innovation Center of Advanced Microstructures, Nanjing University, Nanjing 210093, China\\
\inst{10} State Key Laboratory of Silicon and Advanced Semiconductor Materials, Zhejiang University, Hangzhou 310027, China\\
\inst{11} Institute for Advanced Study in Physics, Zhejiang University, Hangzhou 310058, China
}
\abstract{
We report a transverse-field muon spin relaxation (TF-$\mu$SR) study of the quasi-one-dimensional superconductor \KCA~with measurement temperatures down to 30 mK, or about $0.005T_{c}$. The muon spin relaxation rate is found to saturate at low temperatures, indicating a fully-gapped superconducting state. Through a systematic symmetry analysis incorporating the antisymmetric spin-orbit coupling (ASOC) induced by inversion symmetry breaking, we propose that the superconductivity in \KCA~is likely primarily of spin-triplet nature and belongs to the $A_1''$ irreducible representation ({\it irrep}) of the $D_{3h}$ group. Specifically, a nodeless spin-triplet $A_1''$ pairing can be realized under the condition of a highly anisotropic ASOC and for a $\vec{d}$-vector dominated by $k_z\hat{z}$. The resultant state can also produce distinctive spin susceptibility anisotropy that is consistent with a recent NMR Knight shift measurement. The strong TF-$\mu$SR evidence for nodeless superconductivity~contradicts previous conclusions of nodal pairing. Our finding thus necessitates a critical reexamination of the superconducting gap structure and the pairing symmetry in \KCA.
}
\DeclareUnicodeCharacter{03BC}{\ensuremath{\mu}}
\DeclareUnicodeCharacter{00B5}{\ensuremath{\mu}}
\newcommand{\suppsection}[1]{%
    \par\medskip
    \noindent\textbf{#1}%
    \par\smallskip
}
\AtBeginDocument{\overfullrule=0pt}

\begin{document}
\maketitle
Unconventional superconductivity is often found in materials wherein electrons are confined to move in reduced dimensions. The past several decades of research on unconventional superconductors is exemplified by the discovery of high-$T_c$ Cu-, Fe-, and Ni-based superconductors~\cite{Cu1986,Fe2008,Ni2019,Ni2023wangm}. These high-$T_c$ compounds are characterized by a layered crystal structure and strongly-correlated 3d electrons around the Fermi level, which may be crucial for their rich phase diagram featuring multiple competing or intertwining electronic orders. In contrast, Cooper pairing in quasi-one-dimensional (quasi-1D) crystals is a rarer occurrence. It has only been reported in a handful of instances, such as in organic Bechgaard salts and CrAs~\cite{CrAs} under pressure, as well as in Li$_{0.9}$Mo$_{6}$O$_{17}$~\cite{Li0.9Mo6O17} and Tl$_{2}$Mo$_{6}$Se$_{6}$~\cite{Tl2Mo6Se6}. More recently, a new family of quasi-1D Cr-based superconductors $A_{2}$Cr$_{3}$As$_{3}$ ($A=$ Na, K, Rb, Cs)~\cite{K2Cr3As3,Rb2Cr3As3,Cs2Cr3As3, NaCrAs} has attracted considerable interest. They superconduct at ambient pressure, and, unlike the aforementioned Mo-based superconductors whose Cooper pairing is dominated by Mo-4$d$ electrons, $A_{2}$Cr$_{3}$As$_{3}$ is likely dominated by Cr-$3d$ electrons and may display a plenty of novel phenomena empowered by strong correlations. 

While the pairing symmetry in $A_{2}$Cr$_{3}$As$_{3}$ is still debated, it is most likely an unconventional type. Firstly, their upper critical fields typically exceed the Pauli limiting field~\cite{K2Cr3As3,Rb2Cr3As3,Cs2Cr3As3, NaCrAs,ZHK2017PRB}. Secondly, the Nuclear Magnetic Resonance (NMR) $1/T_1$ data~\cite{Rb2Cr3As3_NMR,K2Cr3As3_NMR,ZhengGQ2019PRL} showed no Hebel-Slichter coherence peak just below $T_{c}$, and its power-law temperature dependence below $T_c$ points to a point nodal gap structure~\cite{Rb2Cr3As3_NMR,ZhengGQ2019PRL}. However, intriguingly, specific heat~\cite{ShaoYJ2018} and tunnel-diode oscillator penetration depth measurements~\cite{YuanHQ2015,PangGM2016JMMM} suggest the existence of line nodes. Third, NMR measurements also revealed enhanced magnetic fluctuations, possibly related to a proximate ferromagnetic critical point~\cite{K2Cr3As3_NMR,Rb2Cr3As3_NMR,ZhengGQ2019PRL}. More recently, another NMR measurement on \KCA~reported Knight shift data consistent with the expectation for a spin-triplet pairing with $\vec{d}$-vector pointing along the crystallographic $c$-axis~\cite{ZhengGQ2021SciAdv}; and a phase-sensitive measurement on the same compound appears to agree with a Cooper pair orbital wavefunction with predominant odd-parity character~\cite{ShenJie2024}. It is worth noting that spin-triplet pairing with $p$-wave and $f$-wave symmetries have both been theoretically predicted for \ACA~\cite{K2Cr3As3_XXW,K2Cr3As3_YZ,K2Cr3As3_LDZ}.


Muon spin relaxation ($\mu$SR) is a powerful technique for investigating the nature of the superconducting state. Previous zero-field $\mu$SR measurement on \CCA~observed enhanced muon relaxation below the superconducting transition~\cite{Cs2Cr3As3_muSR}, indicating that the pairing may break time-reversal symmetry. In contrast, such signals were rather weak, if any, in \KCA~\cite{K2Cr3As3_muSR}. Transverse-field (TF-)$\mu$SR results of these two compounds were interpreted as indicating nodal gaps~\cite{K2Cr3As3_muSR,Cs2Cr3As3_muSR}. However, the measurement of \KCA~reached down to only about 0.6 K ($\approx 0.1T_c$), hindering a convincing identification of the gap nodes. 

In this study, we perform TF-$\mu$SR measurements on polycrystalline samples of K$_{2}$Cr$_{3}$As$_{3}$ down to 30 mK, or about $0.005 T_c$. We find that the muon relaxation rate saturates at low temperatures, clearly evidencing a nodeless pairing. Through a systematic symmetry analysis that accounts for the antisymmetric spin-orbit coupling (ASOC) associated with the broken inversion symmetry, we show that nodeless spin-triplet pairing is only possible under certain conditions. We propose that the pairing in \KCA~most likely falls under the $A_1''$ {\it irrep} of the $D_{3h}$ point group. In particular, nodeless $A_1''$ pairing can be realized in the quasi-1D bands if the following conditions are met: 1) the gap function predominantly features $\vec{d}_{\bk} = k_z\hat{z}$, and 2) the ASOC is highly anisotropic with in-plane ASOC component in \eqref{eq:ASOC} much weaker than the superconducting gap. Due to the sign change of the gap function in momentum space, this pairing is consistent with the absence of the Hebel-Slichter peak~\cite{Rb2Cr3As3_NMR,K2Cr3As3_NMR,ZhengGQ2019PRL}. Moreover, the resultant state also agrees with the aforementioned Knight shift result~\cite{ZhengGQ2021SciAdv}.

The polycrystalline sample was synthesized through two-step solid state reaction described in Ref.~\cite{K2Cr3As3}. To avoid air exposure, the newly grown sample was immersed in Apeizon N-grease and then sealed in an evacuated quartz tube. All procedures were performed in an Ar-filled glove box with H$_{2}$O and O$_{2}$ concentration maintained below 0.1 ppm. The TF-$\mu$SR measurements were conducted at the Centre for Molecular and Materials Science at TRIUMF in Vancouver, Canada using the DR (Pandora) spectrometer mounted in the M15 beamline and the $\mu$SR data was processed by the musrfit package~\cite{musrfit}. The sample was mounted on a silver plate which also provided an external field calibration from muon precession signal. The sample was field-cooled from room temperature to approximately 30 mK. The applied magnetic fields were higher than $H_{c1}$ ($\sim$ 70 Oe~\cite{K2Cr3As3_Hc1}), but significantly lower than $H_{c2}$ ($\sim$ 23 T parallel to the $c$ axis and $\sim$ 37 T in the $ab$ plane~\cite{K2Cr3As3_Hc2}).

\begin{figure}
\includegraphics[width=\columnwidth]{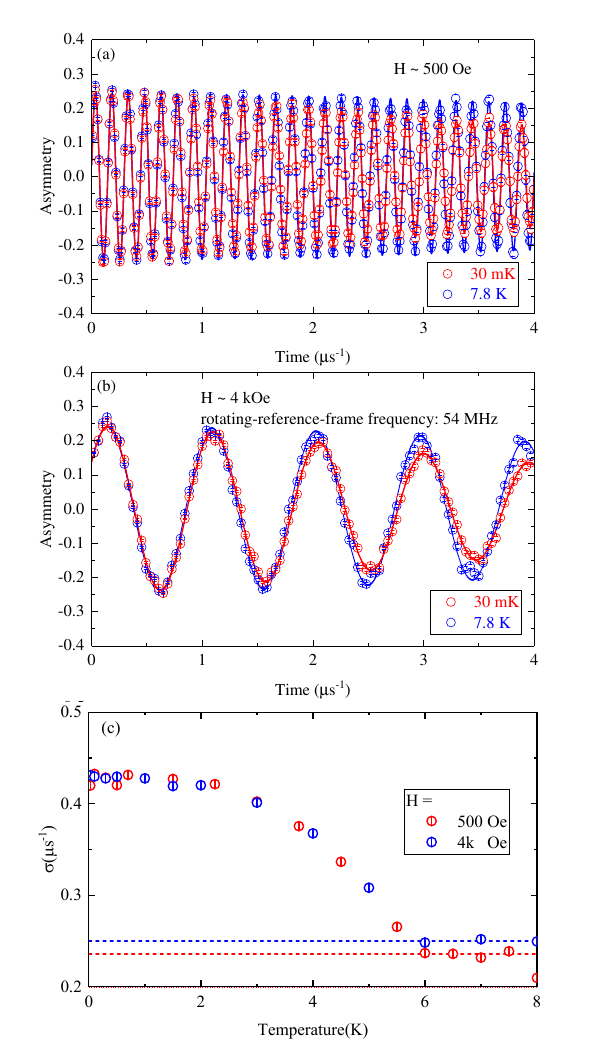}
\caption{(Color online) TF-$\mu$SR spectra obtained under magnetic field (a) $H = 500$ G and (b) $H =  4$ kG. Note that the time spectra at 4 kG is plotted at a reference-rotate-frame with 54 MHz. The lines are the best-fit using \eqref{eq:spectra}. (c) The total muon relaxation rate $\sigma$ extracted from the fitting. The two dashed lines marked the approximated normal-state relaxation rate.}
\label{fig:exptData}
\end{figure}

\begin{figure}
\includegraphics[width=\columnwidth]{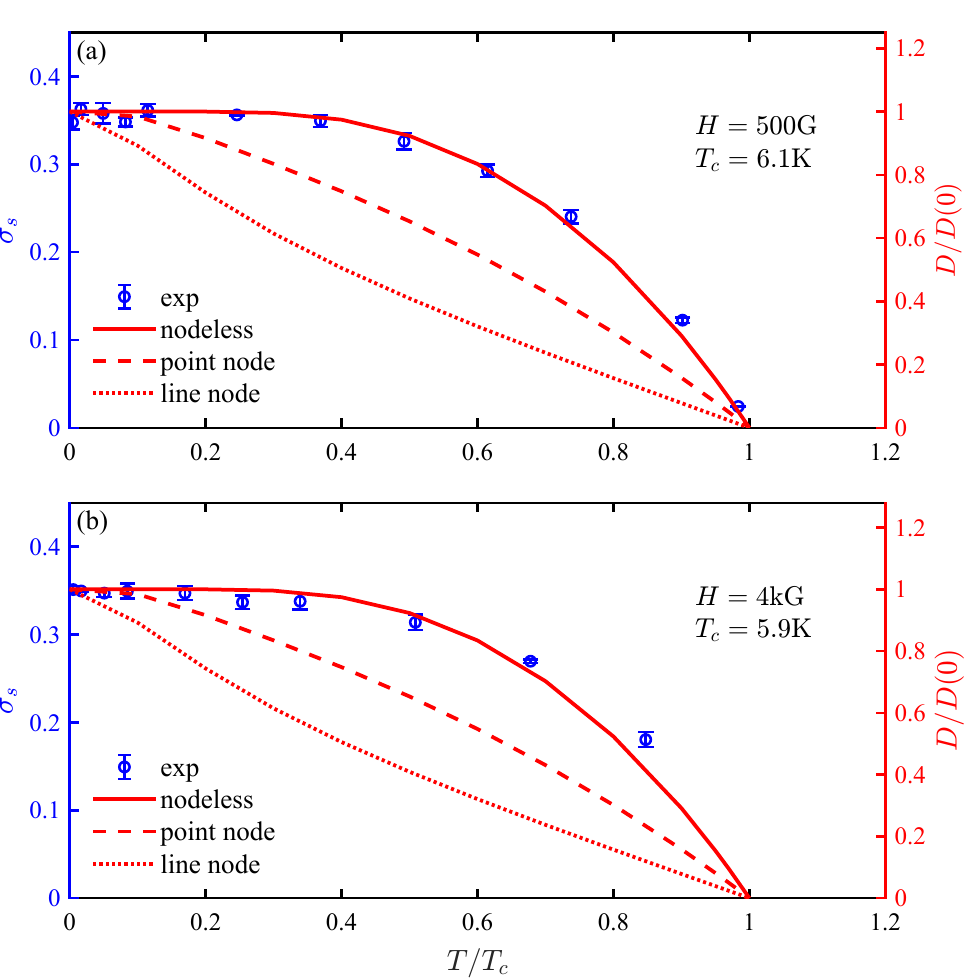}
\caption{(Color online) The temperature-dependent superconducting relaxation rate ($\sigma_{s}$) in $H=500$ G (a) and $H=4$ kG (b). The curves are the temperature-dependent superfluid weight $D$ evaluated for different gap structures, using a temperature-dependent gap amplitude $\Delta(T)$ that is moderately enhanced from the standard BCS value (See Ref.~\cite{supp} for details).}
\label{fig:SCsigma}
\end{figure}

Figure \ref{fig:exptData} (a) and (b) show the comparison of TF-$\mu$SR time spectra measured above and below the superconducting transition at $H=500$ Oe and $4$ kOe, respectively. The inhomogeneous magnetic field distribution in the mixed state leads to a decay of the muon spin polarization, as is evident from the enhanced muon spin relaxation below $T_c$. Also presented in the data is a non-relaxing oscillatory component originating from the silver plate. To separate the contribution from the superconducting sample, a two-component function is applied to fit the spectra, as described by the following functional form~\cite{SonierRMP2000}:
\begin{equation}
A(t)=A_{sh}\cos(\lambda_{\mu}H_{ex}t+\phi)+A_{s}e^{-\frac{\sigma^{2}t^{2}}{2}}\cos(\lambda_{\mu}H_{in}t+\phi) \,,
\label{eq:spectra}
\end{equation}
where $\lambda_{\mu}=2\pi \times 135.5342$ MHz/T is the muon gyromagnetic ratio, and $\phi$ is the initial phase shared by these two components. The first term is the contribution from the silver plate, where $A_{sh}$ denotes the initial asymmetry, and $H_{ex}$ is the magnetic field sensed by muons stopping in the silver plate --- which is essentially the same as the external field. The second term is the sample contribution we focus on, it describes muon spin depolarization in the presence of inhomogeneous local fields. Here, $A_{s}$ denotes the initial asymmetry, and $H_{in}$ is the internal magnetic field that muon experiences. The Gaussian relaxation rate $\sigma$ has two main origins, one from the random background nuclear magnetic dipolar field, $\sigma_n$, and the other from the inhomogeneous magnetic field generated in the mixed state, $\sigma_s$, hence the relation $\sigma=\sqrt{\sigma_{n}^{2}+\sigma_{s}^{2}}$~\cite{SonierRMP2000}. Figure \ref{fig:exptData} (c) shows the temperature dependent $\sigma$ fitted using \eqref{eq:spectra}. It increases sharply below $T_{c}$ and flattens out at low temperatures. It should be noted that this saturation at low temperatures was not revealed in a previous TF-$\mu$SR measurement of \KCA~which only reached down to 0.6 K~\cite{K2Cr3As3_muSR}. Also note that the onset temperature is close to the $T_c \sim 6.1$ K of the best reported value~\cite{K2Cr3As3}, suggesting good sample quality. The random nuclear dipolar field contribution $\sigma_{n}$ is generally temperature independent, whereas the superconducting relaxation rate $\sigma_{s}$ vanishes above $T_c$. Therefore, $\sigma_s$ can be obtained by quadratically subtracting the spectra above $T_c$, giving the results shown in Fig.~\ref{fig:SCsigma}. We see that $\sigma_s$ exhibits a clear exponentially activated behavior. This quantity is related to the magnetic penetration depth $\lambda$, henceforth to the superfluid density $\rho_s$, via the following London relation,
\begin{equation}
\sigma_{s}\propto\frac{1}{\lambda^2}=\frac{\rho_{s}e^{2}}{m^{*}c^{2}} \,.
\end{equation}
Here, $m^\ast$ denotes the electron effective mass. The temperature dependence of the superfluid density is governed by the residual density of states in the superconducting state. Thus the relaxation rate $\sigma_{s}$ in TF-$\mu$SR carries crucial information about the superconducting gap structure. In Fig.~\ref{fig:SCsigma}, we also plot the temperature-dependent superfluid weight (which can be equated to $\rho_s(T)/m^\ast$) expected for nodeless, point nodal and line nodal superconducting states. Indeed, the low-temperature saturated $\sigma_s$ most closely aligns with the behavior of the superfluid weight of the nodeless state. Note that, the calculation, with details given in the Supplementary Materials (SM)~\cite{supp}, were done for a quasi-1D model. However, the key features remain for more generic band structures and are insensitive to the symmetry of the pairing so long as the type of nodal structure is the same.

Symmetry-wise, the superconducting gap functions are classified according to the $D_{3h}$ point group. In view of the many indications of spin-triplet pairing~\cite{K2Cr3As3,K2Cr3As3_NMR,ZhengGQ2019PRL,ZhengGQ2021SciAdv,ShenJie2024}, we focus on the scenario with dominant triplet pairings whose basis functions (i.e.~the $\vec{d}$-vector) are listed in Table~\ref{tab:tab2}. Analyzing the gap structure requires knowledge about the band structure. First-principle calculations predicted that there are quasi-1D and 3D bands, all mainly derived from the Cr 3$d$-orbitals~\cite{K2Cr3As3_HJ,K2Cr3As3_XXW2,K2Cr3As3_PA}. Among them, the quasi-1D bands mainly disperse along the [Cr$_{3}$As$_{3}^{2-}$]$_{\inf}$ chains, hence their Fermi surfaces do not cross the $k_z=0$ plane. The dominant contribution to superconductivity—whether from the 1D or 3D bands—is a subject of ongoing debate~\cite{Taddei2023RPB}. Interestingly, angle-resolved photoemission spectroscopy (ARPES) measurements have only resolved the spectral weight associated with the quasi-1D bands~\cite{K2Cr3As3_ARPES}. Nevertheless, in Table~\ref{tab:tab2} we consider both quasi-1D and 3D bands, but mainly discuss the quasi-1D scenario in the maintext. 

Another complication arises from the ASOC associated with the broken crystalline inversion symmetry. The aforementioned ARPES study~\cite{K2Cr3As3_ARPES} found no ASOC-induced band splitting in \KCA~beyond the resolution limit of 20~meV. However, given an ASOC as large as 60 meV~\cite{K2Cr3As3_HJ} predicted by a detailed first-principle calculation, it is hard to imagine the ASOC being completely absent. Hence, there may well exist an ASOC, although smaller than 20 meV, but still noticeably larger than the superconducting gap of only about 1 meV~\cite{YinJX2025}. The band splitting induced by this ASOC may significantly alter the pairing gap structure. In Table~\ref{tab:tab2}, we classify the gap structure for both scenarios, with and without ASOC. Note that the table is obtained by analyzing a single-orbital model (quasi-1D or 3D) that respects the $D_{3h}$ symmetry. We expect these simplified analyses to provide guidance for more realistic scenarios. 

\begin{table*}[!ht]
\caption{Spin-triplet gap functions in the $D_{3h}$ group (taking $x$ axis to coincide with the $C^\prime_2$ axis), and their gap structure under the circumstances of quasi-1D and 3D Fermi surface geometries, with (w/) and without (w/o) the ASOC. All analyses were based on a lattice model given in the SM~\cite{supp}. When the ASOC is present, we set $\lambda_1=\lambda_2=5\Delta$ in \eqref{eq:ASOC}. There are four classes of gap structure: full gap (F), point nodal (P), line nodal (L) and ungapped (U). For the two-dimensional {\it irrep}s \(E^{\prime}\) and \(E^{\prime\prime}\), we show the gap structure of both the time-reversal invariant and time-reversal symmetry breaking phases, with the latter indicated in the parenthesis. }
    \centering
    \setlength{\tabcolsep}{10pt} 
    \renewcommand{\arraystretch}{1.5} 
    \begin{tabular}{c c c c c c} 
    \hline
    \hline
         \multirow{2}*{{\it irrep} }& 
         \multirow{2}*{gap function ($\vec{d}_{\bs k}$) }
          & \multicolumn{2}{c}{1D} & \multicolumn{2}{c}{3D}   \\ 

        ~ & ~ & w/o ASOC & w/ ASOC  & w/o ASOC & w/ ASOC  \\ 
        \hline 
        \hline
        
        $A_{1}^\prime$ & $k_y(k_y^2-3k_x^2)\hat{z}$ & L & L  & L & L   \\ \hline
        $A_{2}^\prime$ & $k_x(k_x^2-3k_y^2)\hat{z}$ & L & L  & L & L   \\ \hline
        \multirow{3}{*}{$E^\prime$} & $(k_x,k_y)\hat{z}$ & L(P) & L(L)  & L(P) & L(L)    \\ 
        ~ & $(k_z \hat{x}, k_z \hat{y})$ & F(U) & L(U/P)  & L(U) & L(L)  \\ 
        ~ & $(\alpha k_x \hat{z}+ k_z \hat{x}, \alpha k_y\hat{z}+ k_z \hat{y})$& F(U/P) & L(U/P)  & P(L) & L(P)   \\ \hline
        \multirow{3}*{$A_{1}^{\prime\prime}$} & $k_x\hat{x}+k_y\hat{y}$ & P & L &  P & L  \\ 
        ~ & $k_z\hat{z}$ & F & L  & L & L    \\ 
        ~ &  $\alpha'(k_x\hat{x}+k_y\hat{y})+ k_z\hat{z}$& F & L  & F & L  \\ \hline
        $A_{2}^{\prime\prime}$  & $k_y\hat{x} - k_x \hat{y}$ & P & L  & P & L  \\ \hline
        $E^{\prime\prime}$ & $(k_x\hat{x}-k_y\hat{y}, k_y\hat{x}+k_x\hat{y})$ & P(U) & L(P)  & P(U) & L(P)  \\ \hline
   
    \end{tabular}
\label{tab:tab2}
\end{table*}

Let us first consider the case of quasi-1D bands and without the ASOC. Since the 1D Fermi surfaces do not cross $k_z=0$, two distinct $p_z$-wave pairings can realize full gap, that is, the $E'$ pairing with $\vec{d}_{\bs k}=(k_z\hat{x}, k_z\hat{y})$ and the $A''_1$ pairing with $\vec{d}_{\bs k}=k_z\hat{z}$. For the $E'$ pairing, full gap is realized in a time-reversal invariant state condensing only the $k_z\hat{x}$ (or $k_z\hat{y}$) pairing, or their real superposition $k_z (\hat{x} \pm \hat{y})$. In contrast, a time-reversal symmetry broken chiral state with $k_z(\hat{x} \pm i\hat{y})$ is fully-gapped in one spin species and unpaired in the other. This nonunitary state is thus `{\it ungapped}'. 

\begin{figure}
\includegraphics[width=\columnwidth]{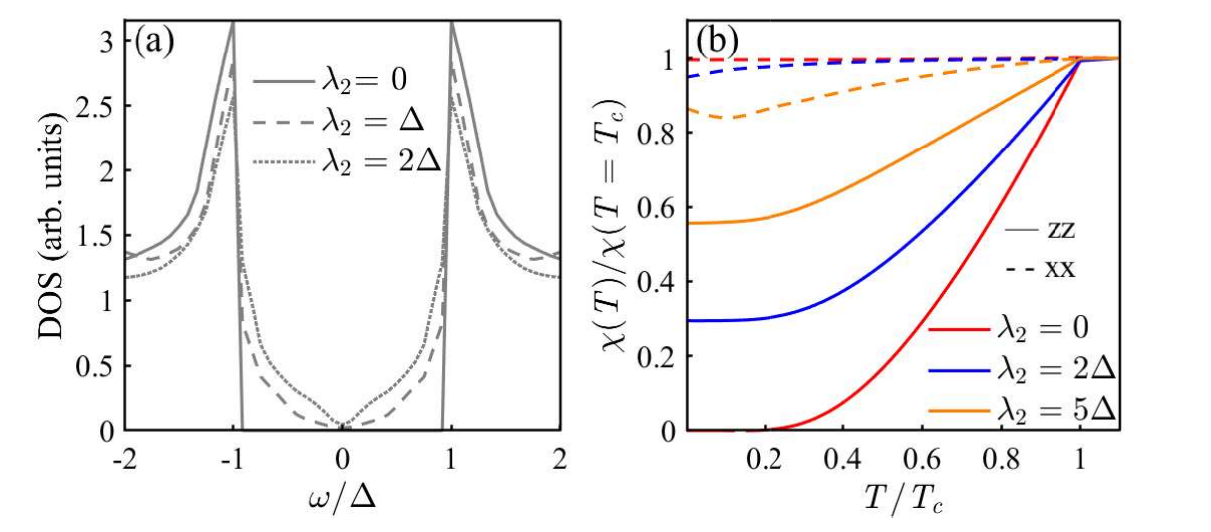}
\caption{(Color online) The zero-temperature density of states (a) and temperature-dependent spin susceptibility (b) of a quasi-1D band in the case of $A^{\prime \prime}_1$ pairing with $\vec{d}_{\bk} = k_z \hat{z}$. The out-of-plane ASOC component is set to $\lambda_1=5\Delta$.}
\label{fig:DOS_spinSUS}
\end{figure}

It should be noted that both the $E'$ and $A''_1$ {\it irrep}s permit multiple symmetry-equivalent gap functions. In the absence of the ASOC, the associated symmetry-equivalent pairings typically represent independent superconducting instabilities. However, if the effective interactions that mediate these pairings are comparable in strength, they may still coexist at low temperatures. The $E'$ {\it irrep} with coexisting gap functions becomes $(\alpha k_x \hat{z}+ k_z \hat{x}, \alpha k_y\hat{z}+ k_z \hat{y})$, while the $A''_1$ gap function becomes $\alpha'(k_x\hat{x}+k_y\hat{y})+ k_z\hat{z}$, where $\alpha$ and $\alpha'$ are real constants determined by microscopic interactions. In this case, it is straightforward to check that the time-reversal invariant $E'$ state (which is also nematic) and the $A''_1$ state both remain fully gapped. 

We next take into account the ASOC. Under the $D_{3h}$ symmetry, it acquires the following general form,
\begin{equation}
\lambda_{\bk} = \lambda_1 k_y(3k_x^2-k_y^2)s_z + \lambda_2[(k_x^2-k_y^2)k_z s_y- 2k_xk_yk_z s_x] \,.
\label{eq:ASOC}
\end{equation}
We analyze the resultant gap structure by employing the lattice realization of this ASOC~\cite{supp}. Note that this ASOC naturally couples the symmetry-equivalent gap functions in both the $E'$ and $A''_1$ {\it irrep}s, in principle allowing them to coexist irrespective of the underlying interactions. The corresponding results in Table \ref{tab:tab2} were obtained under the assumption that the out-of-plane and in-plane ASOC components, $\lambda_1$ and $\lambda_2$, both exceed the pairing amplitude, with $\lambda_1=\lambda_2=5\Delta$. Our analysis reveals that none of the spin-triplet pairing states sustain a nodeless pairing, highlighting the ASOC-induced significant modifications to the gap structure.  

In fact, for any specific spin-triplet pairing, the two ASOC components typically impacts the gap structure in different manner. Hence, full-gap pairing may still be possible in the case of highly-anisotropic ASOC. Specifically, if the in-plane ASOC component is negligible compared to the pairing amplitude, i.e.~$\lambda_2\ll \Delta$, the $A_1''$ state dominated by the $k_z\hat{z}$ pairing can become fully gapped (see Fig.~\ref{fig:DOS_spinSUS} (a)). Moreover, coupled with such an anisotropic ASOC, the $k_z\hat{z}$ pairing can be reconciled with the anistropic Knight shift reported in Ref.~\cite{ZhengGQ2021SciAdv}. In the SM~\cite{supp}, we computed the $xx$ and $zz$ components of the spin susceptibility, $\chi_{xx}$ and $\chi_{zz}$, which in an ideal scenario are measured by the Knight shift under external fields pointing in $x$ and $z$ directions, respectively. Figure~\ref{fig:DOS_spinSUS} (b) shows the behavior of the susceptibilities below the superconducting transition for the $k_z\hat{z}$ pairing, keeping $\lambda_1=5\Delta$. In the case of vanishing $\lambda_2$, $\chi_{xx}$ remains unchanged across $T_c$ while $\chi_{zz}$ drops to zero following the standard Yosida function~\cite{Yosida1958}. At finite but small in-plane ASOC, $\chi_{xx}$ exhibits a slight drop below $T_c$, and $\chi_{zz}$ drops substantially but now saturates to a finite value at zero temperature (see Fig.~\ref{fig:DOS_spinSUS} (b)). These behaviors qualitatively agree with the Knight shift data~\cite{ZhengGQ2021SciAdv}. The agreement persists up to a $\lambda_2$ larger than $\Delta$ but still noticeably smaller than $\lambda_1$. However, the superconducting gap is already closed at $\lambda_2 \simeq \Delta$, as shown in Fig.~\ref{fig:DOS_spinSUS} (a). We stress that, in comparison, $s$-wave pairing typically remains fully-gapped irrespective of the structure of the ASOC. However, all components of its spin susceptibility tend to experience considerable drop below $T_c$~\cite{supp}, in contradiction to the Knight shift data~\cite{ZhengGQ2021SciAdv}. 

Finally, for the 3D bands, the only possible nodeless spin-triplet pairing is the coexistent $A''_1$ pairing, which however is not robust against the ASOC. Nonetheless, since spectroscopic features of the 3D bands are absent~\cite{K2Cr3As3_ARPES}, whether these bands play a role in superconductivity deserves future investigation.

{\bf Concluding remarks.}-- Our TF-$\mu$SR measurement indicates a nodeless superconducting state in \KCA. Guided by our observation as well as prior evidences pointing to dominant spin-triplet pairing in this compound, we classified the gap structure of all possible spin-triplet pairings. It is found that, while pairings in the $E'$ and $A_1''$ {\it irreps} can support nodeless spin-triplet pairing, the gap is not robust against the ASOC associated with broken inversion symmetry. However, a triplet $A_1''$ state with dominant $k_z\hat{z}$ pairing may exhibit a robust full gap in the presence of a highly anisotropic ASOC. This state also reproduces characteristic anisotropic spin susceptibility that is consistent with a recent Knight shift measurement~\cite{ZhengGQ2021SciAdv}. 

A nodeless pairing contradicts the previous conclusions of nodal pairing~\cite{K2Cr3As3_NMR,ZhengGQ2019PRL,YuanHQ2015,K2Cr3As3_muSR,ShaoYJ2018,PangGM2016JMMM}. To this end, we note that the previous TF-$\mu$SR study~\cite{K2Cr3As3_muSR} measured only down to 0.6 K, and the data in their Fig.~3 (b) appear to be also consistent with a nodeless pairing. However, the origin of the discrepancy with the other measurement techniques~\cite{ZhengGQ2019PRL,K2Cr3As3_NMR,YuanHQ2015,ShaoYJ2018,PangGM2016JMMM} remains unclear. In the next step, it would be crucial to repeat the same measurements on single crystal samples of \KCA. 


{\bf Note added:} As this manuscript was prepared for submission, we became aware of a scanning tunneling spectroscopic study and an independent TF~$\mu$SR measurement (both in Ref.~\cite{YinJX2025}) that also suggest a nodeless gap structure in \KCA. 

\acknowledgments
{\bf Acknowledgement.--} We acknowledge helpful discussions with Ying Liu and Jia-Xin Yin. This work was supported by National Key R\&D Program of China under Grants No.~2022YFA1403202 and No.~2022YFA1402701, NSFC under No.~12374042 and No.~11904155, the Guangdong Provincial Quantum Science Strategic Initiative (GDZX2601007), and the Dongguan Key Laboratory of Artificial Intelligence Design for Advanced Materials.

\bibliographystyle{unsrt} 
\bibliography{reference}

\clearpage

\begin{center}
\bfseries
Supplementary Material for\\
``Nodeless spin-triplet pairing in\\
\KCA~evidenced by $\mu$SR''
\end{center}

\setcounter{equation}{0}
\renewcommand{\theequation}{S\arabic{equation}}

\begin{figure}[htbp]
\includegraphics[width=\columnwidth]{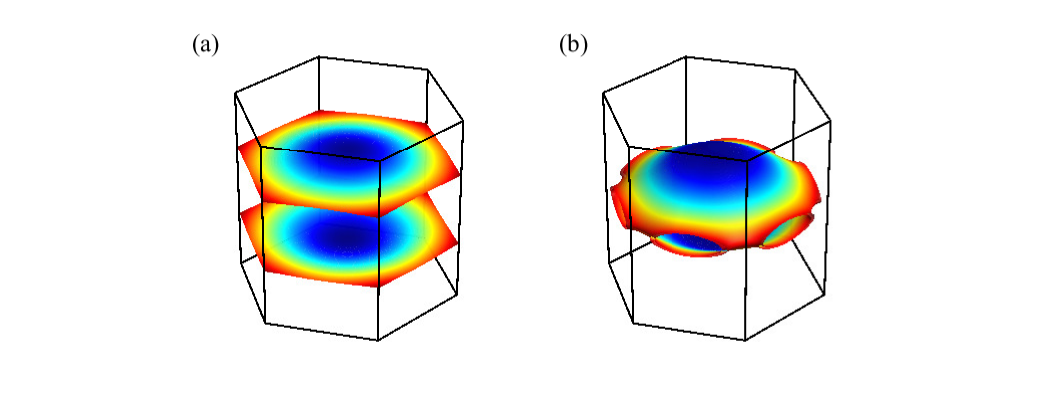}
\caption{(a) Fermi surface of a representative quasi-1D band which disperses primarily in the $k_z$ direction. Here, we take $t_\parallel=0.1, t_z=1$ and $\mu=0$. (b) Fermi surface of a representative 3D band, with $t_\parallel=0.3, t_z=1$ and $\mu=0.6$.}
\label{fig:fs}
\end{figure}

\suppsection{Hamiltonian}
\suppsection{Hamiltonian}
We simulate the band structure of K$_2$Cr$_3$As$_3$ by constructing the tight-binding model of a stacked triangular lattice. The simplest one-band model has the following dispersion relation,
\begin{equation}
    H_{0,\bk} =  t_{\parallel}[\cos{k_x} + 2\cos{\frac{k_x}{2}}\cos{\frac{\sqrt 3 k_y}{2}}] + t_z \cos{k_z}-\mu \,,
\end{equation}
where \(t_z\) denotes the primary hopping along the chain direction and $t_\parallel$ the interchain hopping, and $\mu$ stands for the onsite potential. Quasi-1D and 3D bands are separately modeled by two sets of parameters, with representative Fermi surface geometries shown in Fig.~\ref{fig:fs}.

Since the crystal structure of \KCA~is characterized by the $D_{3h}$ point group, it breaks spatial inversion symmetry. The $k\cdot p$-expanded antisymmetric spin-orbit coupling (ASOC) associated with this point group is given by,
\begin{equation}
\begin{aligned}
H_{\text{SOC},\bk}
={}& \lambda_1 k_y(3k_x^2-k_y^2)S_z\\
&+\lambda_2 k_z
[(k_x^2-k_y^2)S_y-2k_xk_yS_x]\,,
\end{aligned}
\end{equation}
where the real constants $\lambda_1$ and $\lambda_2$ denote the strength of the out-of-plane and in-plane components of the ASOC, respectively. The full normal-state Hamiltonian then follows as $H_{\bk}^\text{normal}= H_{0,\bk}+H_{\text{SOC},\bk}$.

The superconducting stat is described by the following Bogoliubov-de Gennes Hamiltonian,
\begin{equation}
 H_{k}^{bdg}=\begin{pmatrix}  
  H_{k}^\text{normal} & \hat{\Delta}_k &\\  
  \hat{\Delta}_k^{\dagger} & -\left(H_{-k}^\text{normal}\right)^\ast
\end{pmatrix} 
\end{equation} 
where, \(\hat{\Delta}_k\) represents the superconducting gap function. For spin-triplet pairings, $\hat{\Delta}_{\bk} =(\vec{d_{\bk}}\cdot \vec{s})is_y$, where $\vec{d}_{\bk}$ is the $d$-vector describing the spin-space structure of the pairing. Table I in the maintext lists the $k\cdot p$-expanded $d$-vectors of the six {irrep}s of the $D_{3h}$ group. 

In lattice realizations of the ASOC and the $d$-vectors, we employ the following lattice harmonics in place of the linear, quadratic, and cubic powers of the expressions,
\begin{equation}
\begin{aligned}
         k_x &\longrightarrow  \frac{1}{\sqrt{3}}(\sin{k_x} + \cos{ \frac{\sqrt{3}k_y}{2}} \sin {\frac{k_x}{2}})
         \\
        k_y &\longrightarrow \sin {\frac{\sqrt{3}k_y}{2}} \cos{ \frac{k_x}{2}}   \\
        k_z &\longrightarrow \sin{k_z} \\
        k_x^2 - k_y^2 &\longrightarrow  -(\cos{k_x}-\cos{\frac{\sqrt{3}k_y}{2}}\cos{\frac{k_x}{2}})
         \\
        2k_xk_y &\longrightarrow \sqrt{3}\sin {\frac{\sqrt{3}k_y}{2}} \sin {\frac{k_x}{2}}   \\
        k_x(k_x^2-3k_y^2) &\longrightarrow \sin {2k_x} - 2\cos{(\sqrt{3}k_y)}\sin{k_x}\\
        k_y(k_y^2-3k_x^2) &\longrightarrow 
        2\sin{\frac{\sqrt{3}k_y}{2}}\cos{\frac{3k_x}{2}}-\sin{\sqrt{3}k_y}
\end{aligned}
\end{equation}

\begin{figure}[htbp]
\includegraphics[width=\columnwidth]{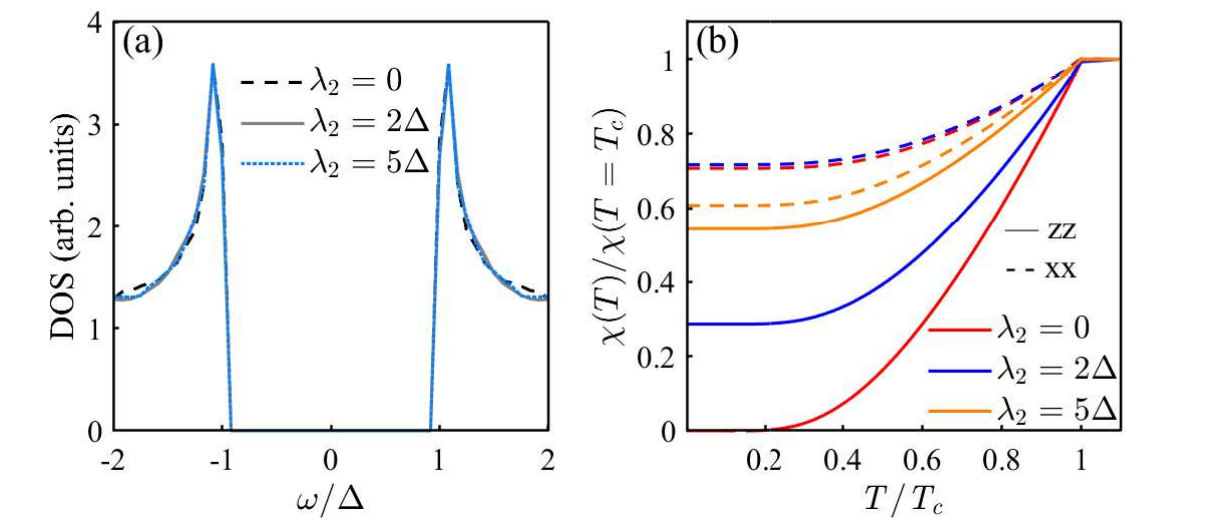}
\caption{The zero-temperature density of states (a) and temperature-dependent spin susceptibility (b) of a quasi-1D band with $s$-wave pairing. The out-of-plane ASOC component is set at $\lambda_1=5\Delta$.}
\label{fig:DOS_supp}
\end{figure}

\suppsection{The DOS and susceptibility of the s-wave state}
Figure \ref{fig:DOS_supp} presents the DOS and temperature-dependence of the spin susceptibility of an $s$-wave superconducting state, for various choices of the in-plane component of the ASOC. The out-of-plane ASOC component is kept at $\lambda_1=5\Delta$. 

\begin{figure}[htbp]
\includegraphics[width=\columnwidth]{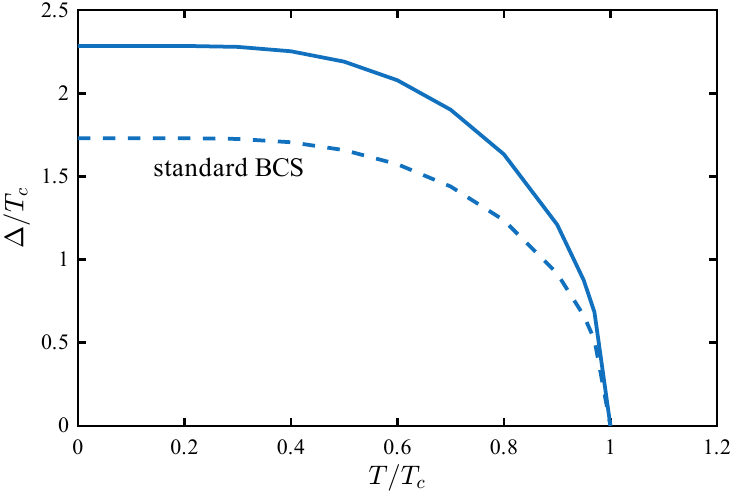}
\caption{The amplitude of the gap function (solid) as a function of temperature, employed in the calculation of the superfluid weight in the current work. The dashed curve displays the gap amplitude from the standard mean-field BCS approximation.}
\label{fig:thdelta}
\end{figure}

\suppsection{Superfluid Weight}
The superfluid weight is calculated using the standard linear response formula~\cite{liangBandGeometryBerry2017}
\begin{equation}
    D_{\mu\nu}=\frac{1}{\beta}\sum_{\omega_{n},\mathbf{k}}\mathrm{Tr}\left\{ \partial_{\mu}\partial_{\nu}H^{\mathrm{bdg}}\mathcal{G}+\mathcal{G}\partial_{\mu}H^{\mathrm{bdg}}\tau_z \mathcal{G}\partial_{\nu}H^{\mathrm{bdg}}\tau_z \right\},
\end{equation}
where $\partial_{\mu}\equiv\partial_{k_{\mu}}$, $\beta=1/k_BT$, $\omega_{n}$ denotes the fermionic Matsubara frequency and $\mathcal{G}$ is the Gor’kov Green’s function associated with the BdG Hamiltonian. In a single-band system, the superfluid weight is equal to $\rho_s(T)/m^*$.\\
We compute the $zz$ component of the superfluid weight, as the model is quasi-1D along the $z$ direction, and the SOC effect is neglected. The superconducting gap functions of nodeless, point node, and line node are set as
\begin{eqnarray*}
    \Delta_{\bm{k}}^{\mathrm{F}} &=& \Delta(T) \,,\nonumber \\ 
    \Delta_{\bm{k}}^{\mathrm{P}}&=& (k_x+ik_y)\Delta(T) \,, \nonumber \\
    \Delta_{\bm{k}}^{\mathrm{L}}&=& k_x\Delta(T) \,,
\end{eqnarray*}
where $\Delta(T)$ gives the temperature-dependent gap amplitude. In this calculations, we use a form of $\Delta(T)$ which follows the BCS-like behavior as sketched in Fig.~\ref{fig:thdelta}. Note that, to yield a better fit to the experimental data, we have used a $T=0$ gap amplitude $\Delta(T=0)\approx 2.25T_c$, which is moderately enhanced from the standard BCS value of $1.73T_c$. This enhancement may be consistent with the strong correlations in \KCA. 

\end{document}